\documentclass[aps,prl,10pt,twocolumn,superscriptaddress,longbibliography,floatfix]{revtex4-2}

\usepackage[utf8]{inputenc}
\usepackage[T1]{fontenc}
\usepackage{amsmath,amssymb}
\usepackage{graphicx}
\usepackage{microtype}
\usepackage{booktabs}
\usepackage{array}
\usepackage{xcolor}
\usepackage{placeins}
\usepackage[colorlinks=true,linkcolor=blue!65!black,citecolor=blue!65!black,urlcolor=blue!65!black]{hyperref}

\newcommand{\Ha}{\mathrm{Ha}}
\newcommand{\mHa}{\mathrm{mHa}}
\newcommand{\TOFF}{\mathrm{TOFF}}
\newcommand{\SOSSA}{\mathrm{SOSSA}}
\newcommand{\DFTHC}{\mathrm{DF\text{-}THC}}
\newcommand{\QPE}{\mathrm{QPE}}
\newcommand{\SELECT}{\mathrm{SELECT}}
\newcommand{\IQFT}{\mathrm{iQFT}}

\newcommand{\ket}[1]{|#1\rangle}
\newcommand{\bra}[1]{\langle#1|}

\renewcommand{\arraystretch}{1.04}
\begin{document}
\setcounter{secnumdepth}{0}

\title{Reducing the Cost of Formally Verified Quantum Phase Estimation for FeMoco}

\author{Hao Wu}
\affiliation{State Key Laboratory of Precision and Intelligent Chemistry, Hefei National Laboratory, University of Science and Technology of China, Hefei, China}

\author{Honghui Shang}
\email[Corresponding author: ]{shanghui.ustc@gmail.com}
\affiliation{State Key Laboratory of Precision and Intelligent Chemistry, Hefei National Laboratory, University of Science and Technology of China, Hefei, China}

\date{December 24, 2026}

\begin{abstract}
We verify three quantum phase estimation circuits for a 76-orbital, 113-electron fixed-point FeMoco Hamiltonian. Lean~4 certifies a $1\,\mHa$ capped root-mean-square error bound for every eigenstate in the 113-electron sector. On 333-qubit P450, independent search cuts verified $T$ gates by $0.57\%$. On FeMoco, schedule shortening and walk recompilation cut $T$ gates by $9.02\%$ from our baseline to $2.50\times10^9$ on 734 logical qubits. With four factories, we estimate $6.454\,\mathrm{h}$ of magic-state supply per shot, $25.9\%$ below Low \textit{et al.} and $17.4\%$ below Fu and Shang in the same model.
\end{abstract}

\maketitle

Small savings and systematic errors can both accumulate over tens of thousands of walk queries in a molecular phase-estimation circuit. Once direct simulation becomes impractical~\cite{Preskill2025Megaquop}, how can we verify that a cheaper circuit still measures the intended energy?

Shirobokov \textit{et al.}~\cite{Shirobokov2026} combined AI-assisted search with Lean~4~\cite{deMoura2021Lean4} to verify a 333-qubit quantum phase estimation ($\QPE$) program for cytochrome P450 Compound~I, releasing~\cite{DeepMindFormalQC2026} the verification library (building on quantum program logics~\cite{Feng2021QHL}), problem specification, and proofs. Replaying those proofs checks the published solution; finding a cheaper one requires a new search.

We first perform an independent search on P450, then address the nitrogenase iron--molybdenum cofactor (FeMoco), a canonical benchmark for fault-tolerant resource estimation~\cite{Reiher2017,Li2019FeMoco,Berry2019Qubitization,vonBurg2021,Lee2021THC,Goings2022,Bauer2020ChemRev,Lee2023Advantage}. For the 76-orbital model, Zhai \textit{et al.}~\cite{Zhai2026FeMoco} extrapolated the ground-state energy with an estimated uncertainty of order $1\,\mathrm{kcal/mol}$. Here we specify an energy measurement and verify three circuits for the same 113-electron problem. At fixed accuracy, when does lowering the cost per query save more than reducing the query count?

\textit{Independent optimization on P450.}---Starting from the published 58-orbital, 63-electron walk~\cite{Shirobokov2026,DeepMindFormalQC2026}, we used AI coding agents (analogous to Ref.~\cite{Khattar2026Agentic}) to search over classical trial wave functions and walk circuits, extending formal circuit verification~\cite{Hietala2021VOQC,Zhou2023CoqQ,Fu2026Givens} to the full Lean~4 program. For every reported design, the standalone Lean comparator~\cite{LeanComparator2025} replayed the accuracy and cost proofs against the fixed specification for initialized ancillas and all disjoint register placements.

\begin{figure}[!tp]
\centering
\includegraphics[width=\columnwidth]{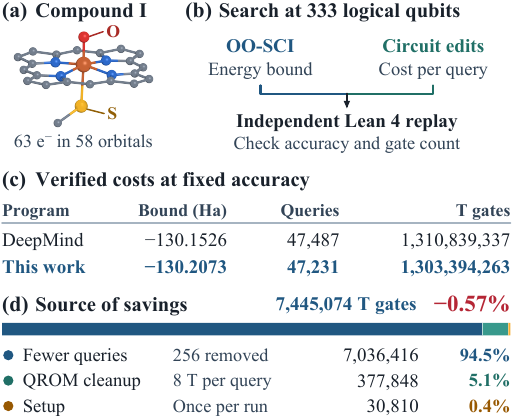}
\caption{Independent optimization of cytochrome P450. (a) Compound I model without hydrogens~\cite{Goings2022}. (b) Energy and cost certificates are checked against the same specification. (c) Comparison with DeepMind~\cite{Shirobokov2026}. (d) The bar shows savings in row order. Fewer queries account for $94.5\%$.}
\label{fig:p450}
\end{figure}

The leading $T$ count is $Mt$, with $M$ walk queries at interior cost $t$. A tighter energy upper bound narrows the phase-estimation window. Using orbital-optimized selected configuration interaction (OO-SCI)~\cite{Holmes2016HCI,Yao2021OOSCI}, we check the energy of a 6,000-determinant classical witness in Lean (requiring no quantum preparation), lowering the bound from $-130.1526$ to $-130.2073\,\Ha$ ($54.7\,\mHa$). This removes 256 of 47,487 queries and saves $7{,}036{,}416\,T$ (Fig.~\ref{fig:p450}).

\begin{figure*}[t]
\centering
\includegraphics[width=\textwidth]{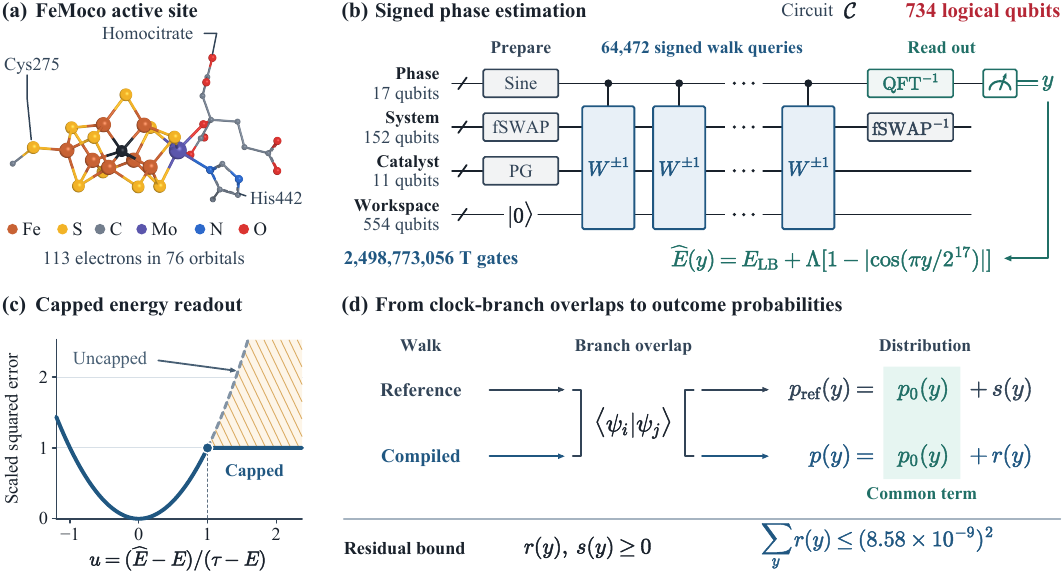}
\caption{Machine-checked phase estimation for FeMoco-76. (a) Active site from Li \textit{et al.}~\cite{Li2019FeMoco} (PDB 3U7Q~\cite{Spatzal2011,PDB3U7Q}; Cys275 and His442 start at C$\beta$). (b) Circuit $\mathcal C$: PG prepares the catalyst, phase bits select walk direction, and fSWAP reorders orbitals. (c) For $E<\tau$, squared error in units of $(\tau-E)^2$ is $\min(u,1)^2$. Hatching shows the squared error removed by capping. (d) Branch overlaps equate ideal terms, and residual mass in Eq.~\eqref{eq:resid} enters the budget for all normalized 113-electron eigenstates of $H_F$.}
\label{fig:overview}
\end{figure*}

Grouping terms in the quantum read-only memory (QROM)~\cite{Babbush2018LinearT} cleanup cuts its cost from 212 to $204\,T$ per query at unchanged width, saving $377{,}848\,T$ plus $30{,}810\,T$ in setup. At 333 qubits, the verified bound drops by $7{,}445{,}074\,T$ ($0.57\%$, $94.5\%$ from fewer queries).

\section{Verified phase estimation for FeMoco}
We use the 76-orbital active space of Li \textit{et al.}~\cite{Li2019FeMoco} and published double-factorized tensor-hypercontraction ($\DFTHC$) factors~\cite{Low2025SOSSA,Rubin2025Zenodo}. After the one-body correction of Ref.~\cite{Shirobokov2026}, we freeze $H_F$ at $(b_{\rm coeff},b_{\rm rot})=(9,15)$ bits. The readout guarantee applies only to this $H_F$ (Appendix~\ref{app:proof}). We encode the 113-electron sector, decoder, gate set, ancilla initialization, and cost rules in Lean; the system register grows from 116 qubits for P450 to 152 for FeMoco (Fig.~\ref{fig:overview}).

\interlinepenalty=10000\relax For any normalized 113-electron eigenstate of energy $E$ and cutoff \mbox{$\tau\leq E_0+0.1\,\Ha$} ($E_0$ the ground energy), we require the decoded energy $\widehat E$ to satisfy
\begin{align}
  \mathbb E\big[(C_\tau(\widehat E)-C_\tau(E))^2\big]&\leq(1\,\mHa)^2, \nonumber\\
  C_\tau(x)&=\min(x,\tau).
  \label{eq:capped_rmse}
\end{align}
\interlinepenalty=0\relax This also limits false low readings: an eigenstate above $\tau$ has at most $1\%$ probability of reading $\ge10\,\mHa$ below the cutoff $\tau$ (Appendix~\ref{app:proof}).

Starting from $\mathcal A$, we shorten the schedule at fixed width ($\mathcal B$), then recompile the walk at fixed query count ($\mathcal C$). The standalone comparator checked all three proofs against one specification using only Lean's three standard axioms and no placeholders (Appendix~\ref{app:surface}). For $\mathcal C$, it verified Eq.~\eqref{eq:capped_rmse}, zero native Toffolis, and a canonical count of $2{,}498{,}773{,}056\,T$ on 734 logical qubits (including the 17-qubit phase register).

\clubpenalty=10000\relax\textit{What the proof establishes.}---For circuit $\mathcal C$, the recompiled and reference walks have the same compressed operator on inputs with the ideal catalyst. The walk recurrence fixes all pairwise overlaps of the clock branches. Combining these overlaps with the clock amplitudes gives both circuits the same \mbox{ideal contribution $p_0$ [Fig.~\ref{fig:overview}(d)]},
\begin{align}
 p(y)&=p_0(y)+r(y),\quad p_{\rm ref}(y)=p_0(y)+s(y),\nonumber\\
 r(y),s(y)&\geq0,\qquad\sum_y r(y)\leq(8.58\times10^{-9})^2.
 \label{eq:resid}
\end{align}
\clubpenalty=150\relax Up to global phase, the prepared catalyst lies within $8.58\times10^{-9}$ of the ideal state; since $s\geq0$, excess mean squared error is at most the mass of $r$ times the maximum squared loss (Appendix~\ref{app:proof}).

\begin{figure*}[t]
\centering
\includegraphics[width=\textwidth]{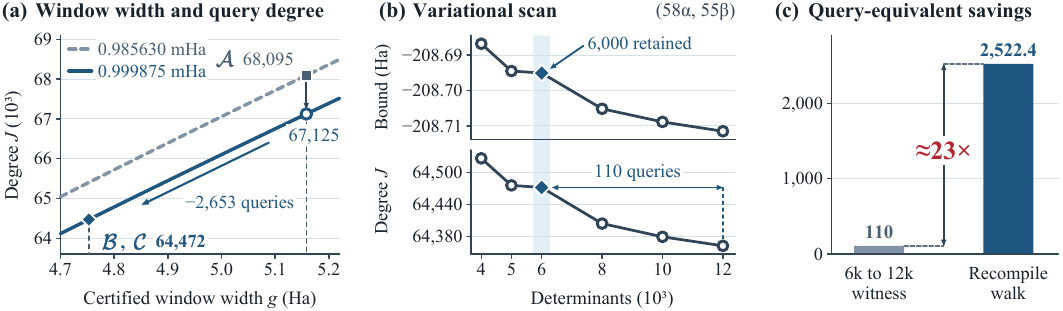}
\caption{Shortening the FeMoco schedule. (a) $\mathcal A$ omits four of $J=68{,}095$ queries; the open point applies the revised allowance without trimming at fixed witness. (b) Open circles are computed scan points (not replayed); the filled diamond marks the 6,000-determinant witness verified in $\mathcal B$ and $\mathcal C$. (c) Recompilation equals 2,522.4 queries at $\mathcal B$'s step cost.}
\label{fig:variational}
\end{figure*}

\section{Reducing the query count}
With sum-of-squares spectral amplification~\cite{Low2025SOSSA,King2026SOSSA}, $E=E_{\rm LB}+\Lambda(1-\cos\phi)$, where $E_{\rm LB}$ is a lower bound and $\Lambda$ the normalization. A certified upper bound $E_{\rm ub}$ on $E_0$ fixes a window of width $g=E_{\rm ub}+0.1\,\Ha-E_{\rm LB}$. Reducing $g$ lowers the phase-to-energy slope $\sqrt{g(2\Lambda-g)}$ at the upper edge. For the sine window~\cite{BerryWiseman2000,Shirobokov2026} we choose the reference degree $J$ to satisfy
\begin{equation}
 \label{eq:query_cond}
 \frac{\pi\sqrt{g(2\Lambda-g)}}{2(J+1)}\leq\varepsilon_{\rm id},
\end{equation}
where $\varepsilon_{\rm id}$ is the error allowance after implementation errors.

Circuit $\mathcal A$ runs 68,091 queries, omitting four steps of $J=68{,}095$ and charging that truncation to implementation error ($\varepsilon_{\rm id}=0.985630\,\mHa$). Removing truncation and tightening preparation and $\IQFT$ error bounds brings the implementation allowance to $0.125\,\mu\Ha$ at the 6,000-determinant design ($\varepsilon_{\rm id}=0.999875\,\mHa$); as a counterfactual at fixed 200-determinant CIPSI~\cite{Huron1973CIPSI} witness, this yields 67,125 queries ($-966$). A 6,000-determinant OO-SCI witness lowers $E_{\rm ub}$ by $405.0\,\mHa$, removing 2,653 more queries (Fig.~\ref{fig:variational}). Despite differing spin populations, each witness validly bounds the 113-electron minimum (Table~\ref{tab:app_witness}); with $47{,}028\,T$ lower auxiliary overhead, $\mathcal B$ saves $146{,}015{,}774\,T$ at fixed width.

At fixed spin populations, doubling to 12,000 determinants would save only 110 queries, matching $110\times40{,}334/64{,}472\simeq69\,T$ per query in $\mathcal B$.

\section{Walk recompilation}
\textit{Slot sharing.}---Adapting the two-pass selection of Ref.~\cite{Shirobokov2026}, we assign one-body indices $2k+p$ to pass $p\in\{0,1\}$. Circuit $\mathcal B$ reserves 38 wires for the 38 active one-body indices per pass and $\lceil855/2\rceil=428$ wires for pairs of two-body vectors, 466 in all.

\begin{figure}[!tp]
\centering
\includegraphics[width=\columnwidth]{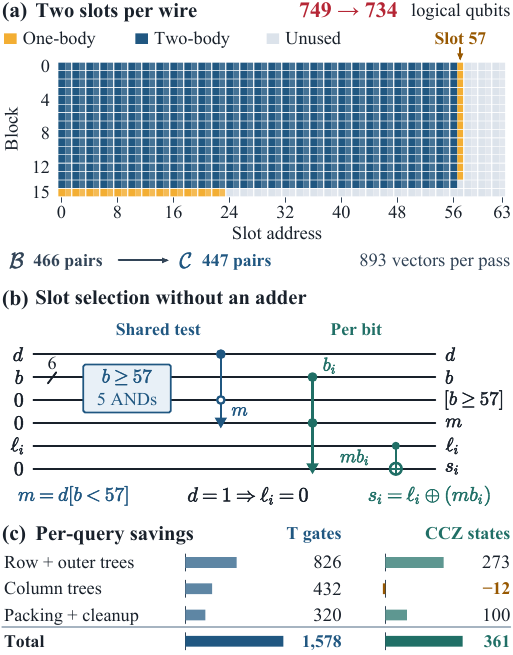}
\caption{Recompiling the walk. (a) Even--odd pairs share wires; blocks 0--13 reuse slot 57. (b) One slot bit (scratch/cleanup omitted). Since $d=1\Rightarrow\ell_i=0$, $\ell_i$ and $m b_i$ are mutually exclusive; triangles are temporary ANDs. (c) Per-query $T$ and CCZ savings (negative means higher demand).}
\label{fig:recompilation}
\end{figure}

Circuit $\mathcal C$ uses 64-slot blocks: two-body vector $(r,b)$ sits at $64r+b$ ($0\le r<15$, $0\le b<57$), 14 one-body vectors fill slot 57 of blocks 0--13, and 24 fill block 15 (Fig.~\ref{fig:recompilation}):
\begin{equation}
 z(k)=\begin{cases}
  960+k, & 0\le k<24,\\
  64(k-24)+57, &24\le k<38 ,
 \end{cases}
 \label{eq:address_map}
\end{equation}
with bit assignments in Appendix~\ref{app:compilation}.

Only rows $x<76$ contribute to $\ell_i$. The two-body flag $d=[76\le x<361]$ thus satisfies $d=1\Rightarrow\ell_i=0$. With $m=d[b<57]$, the mutually exclusive terms in $s_i=\ell_i\oplus(mb_i)$ give $\ell_i$ for one-body rows, $b_i$ for valid two-body columns, and zero otherwise. Six bits share one test without an adder.

With at most two vectors per wire, the packed layout attains the minimum of $\lceil(855+38)/2\rceil=447$ one-hot wires. Total width falls from 749 to 734 qubits.

\textit{Cost per query.}---Both Givens cores stay unchanged~\cite{Kivlichan2018,Shirobokov2026} ($30{,}396\,T$). Pruning row, column, and outer trees saves 438, 432, and $388\,T$, and packing plus cleanup saves $320\,T$ (Appendix~\ref{app:compilation}). Interior cost drops from $40{,}334$ to $38{,}756\,T$ ($-1{,}578\,T$ vs.\ the $69\,T$ threshold; non-Givens cost $-15.88\%$, $9{,}938\to8{,}360\,T$). Overhead $T_{\rm aux}=T-Mt$ drops from $96{,}232$ to $96{,}224\,T$, giving
\begin{equation}
 T_{\mathcal B}-T_{\mathcal C}=64{,}472\cdot1{,}578+8=101{,}736{,}824 ,
 \label{eq:total_saving}
\end{equation}
or 2,522.4 queries at $\mathcal B$'s rate ($\approx23\times$ the projected witness-doubling gain).

\begin{table*}[t]
\renewcommand{\arraystretch}{1.19}
\centering
\caption{FeMoco circuits at fixed specification. Supply estimates use four factories and mixed conversion.}
\label{tab:femoco_summary}
\small
\setlength{\tabcolsep}{3pt}
\begin{tabular*}{\textwidth}{@{\extracolsep{\fill}}lrrrrrr@{}}
\toprule
Circuit & Logical $Q$ & Queries $M$ & Canonical $T$ count & Supply (h) & Phys.\ qubits ($10^6$) & Volume ($10^6\ \text{qubit}\cdot\text{h}$) \\
\midrule
$\mathcal{A}$ \quad Shared (CIPSI) & 749 & 68,091 & 2,746,525,654 & 7.030 & 2.368 & 16.65 \\
$\mathcal{B}$ \quad Shared (OO-SCI) & 749 & 64,472 & 2,600,509,880 & 6.656 & 2.368 & 15.76 \\
\textbf{$\mathcal{C}$ \quad Packed (OO-SCI)} & \textbf{734} & \textbf{64,472} & \textbf{2,498,773,056} & \textbf{6.454} & \textbf{2.332} & \textbf{15.05} \\
\bottomrule
\end{tabular*}
\end{table*}

\section{Magic-state demand and physical footprint}
Circuit $\mathcal C$ uses $2{,}498{,}773{,}056\,T$, but physical cost depends on gate grouping. In the AutoCCZ model~\cite{Gidney2019AutoCCZ}, four $T$ gates in a temporary AND consume one CCZ state, whereas catalytic conversion supplies only two isolated $T$ states per CCZ. With $T_{\rm AND}$ denoting complete AND-block $T$ gates in the walk, CCZ demand is
\begin{equation}
 K_{\rm mix}=\frac{T_{\rm AND}}4+
 \left\lceil\frac{T-T_{\rm AND}}{2}\right\rceil .
 \label{eq:kmix}
\end{equation}
We set $T_{\rm AND}=M t_{\rm AND}$ where $t_{\rm AND}$ counts $T$ gates in complete AND blocks per interior query. We charge all boundary and setup costs beyond $Mt$ at the isolated rate (Table~\ref{tab:app_physical}, Appendix~\ref{app:surface}). The CCZ demand per interior query is
\begin{align*}
 \mathcal B\quad &33{,}100/4+7{,}234/2=11{,}892,\\
 \mathcal C\quad &31{,}388/4+7{,}368/2=11{,}531,
\end{align*}
so demand falls even as the isolated $T$ count rises.

\textit{Column encoders.}---Replacing 912 AND-block $T$ gates with 480 isolated $T$ gates across four column encoders saves $432\,T$ yet raises demand from 228 to 240 CCZ per~query. 
Let $\rho$ denote the price of an isolated $T$ gate relative to a $T$ gate in an AND block. At $\rho/4$ CCZ per isolated $T$ gate, the costs $228$ and $120\rho$ break even at
\begin{equation}
  \rho_* = 228/120 = 1.90 .\label{eq:price}
\end{equation}
At catalytic rate $\rho=2$, fewer $T$ gates thus demand more CCZ states.

Row and outer pruning save 273 CCZ per query, packing and cleanup save 100, and columns cost 12 extra. The net saving is 361 CCZ per query, or $23.27$ million in total ($766{,}749{,}140\to743{,}474{,}744$).

\textit{Physical resource model.}---We estimate magic-state supply times per shot with OpenFermion~\cite{McClean2020OpenFermion} (\mbox{$p_{\rm phys}=10^{-3}$}, $1\,\mu\mathrm{s}$ cycle, $50\%$ routing overhead with $n=\lceil1.5 Q\rceil$ patches, four AutoCCZ factories; Appendix~\ref{app:surface}), minimizing spacetime volume $Q_{\rm phys}t_{\rm supply}$ over odd $7\le d\le33$ and $(d_1,d_2)$ subject to $p_{\rm fail}<0.10$.

All three verified designs and the Low \textit{et al.} baseline select $d=27$ and factory cycle $r_f=125$ (Table~\ref{tab:app_physical}), using $K_{\rm mix}$ for $\mathcal A$--$\mathcal C$ and one CCZ per Toffoli for Low \textit{et al.} Reducing $n$ from 1,124 ($\mathcal B$) to 1,101 ($\mathcal C$) frees $23\times2(27+1)^2=36{,}064$ physical qubits. These estimates exclude trial-state preparation, overlap repetitions, and detailed routing; Lean certifies the logical circuit for $H_F$, leaving molecular preprocessing and hardware estimates outside its scope.

\section{FeMoco resource comparison}
\begin{figure*}[t]
\centering
\includegraphics[width=\textwidth]{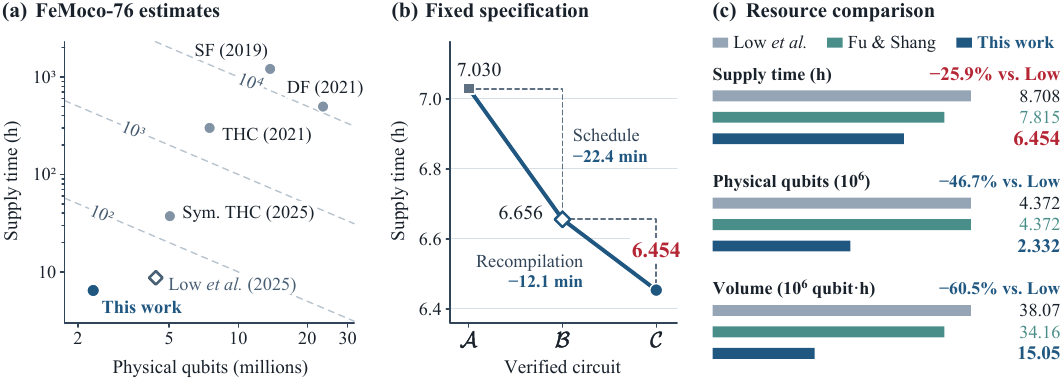}
\caption{FeMoco-76 estimates with four AutoCCZ factories (Appendix~\ref{app:surface}). (a) Single-shot supply times from historical counts~\cite{Low2025SOSSA} and $\mathcal C$; diagonals mark constant volume ($\mathrm{M\cdot h}$). (b) Fixed-specification optimization. (c) $\mathcal C$ vs.\ Low \textit{et al.}~\cite{Low2025SOSSA} and Fu and Shang~\cite{Fu2026Givens} under one hardware model and each design's conventions (bars normalized to Low \textit{et al.}).}
\label{fig:climax}
\end{figure*}

At fixed accuracy for $H_F$, schedule reduction saves 22.4 min and walk recompilation another 12.1 min (Fig.~\ref{fig:climax}), cutting supply time by $8.19\%$ and $T$ gates by $9.02\%$ (Table~\ref{tab:femoco_summary}).

With four factories, $\mathcal C$ requires an estimated $6.454\,\mathrm{h}$ on $2.332$ million physical qubits versus $8.708\,\mathrm{h}$ on $4.372$ million qubits from Low \textit{et al.}'s counts~\cite{Low2025SOSSA} in the same estimator ($6.0\%$ fewer queries and $21.2\%$ fewer CCZ states per query):
\begin{equation}
 \frac{t_{\rm supply}(\mathcal C)}{t_{\rm supply}(\rm Low)}
 \simeq\frac{64{,}472}{68{,}572}\times\frac{11{,}531.75}{14{,}629}
 \simeq 0.741 .
 \label{eq:supplyratio}
\end{equation}
The $25.9\%$ shorter supply time and smaller footprint cut spacetime volume by $60.5\%$ ($38.07\to15.05\ \mathrm{M\cdot h}$). Even when only temporary ANDs in the 296 tail rotations receive the four-$T$ rate, the estimated supply time remains $6.704\,\mathrm{h}$, $23.0\%$ below Low \textit{et al.} (Table~\ref{tab:app_physical}). 

Under their interpretation of the angle grid and rotation convention in Ref.~\cite{Low2025SOSSA}, Fu and Shang~\cite{Fu2026Givens} verified a fused Givens circuit and reduced the estimated step cost from 14,629 to 13,129 Toffolis. At 68,572 queries and 1,454 logical qubits, we obtain $7.815\,\mathrm{h}$ in our model. Circuit $\mathcal C$ uses $6.0\%$ fewer queries and $12.2\%$ fewer CCZ equivalents per query on average, cutting supply time by $17.4\%$ ($14.2\%$ with tail-only credit) [Fig.~\ref{fig:climax}(c)]. Most of the $46.7\%$ reduction in physical qubits is already present in $\mathcal A$, which adapts the paired selection of Ref.~\cite{Shirobokov2026}.

Whereas the final $\DFTHC$ resource estimates of Low \textit{et al.} approximate $E_0$ with CCSD(T) (which is not variational), our query schedule rests on a machine-checked variational upper bound without assuming proximity to the exact ground state, and our capped readout guarantee covers every 113-electron eigenstate (Appendix~\ref{app:proof}).

\section{Discussion}
Shortening the query schedule accounted for $94.5\%$ of the $T$ gates saved on P450, whereas on FeMoco schedule reduction and lower auxiliary overhead contributed $58.9\%$ ($146.0\times10^6\,T$) and walk recompilation $41.1\%$ ($101.7\times10^6\,T$). At the 6,000-determinant design point, however, doubling the witness would remove only 110 queries; recompiling the walk at fixed query count saved $23$ times as many $T$ gates while preserving the verified readout guarantee.

The total energy extrapolated for the underlying active space~\cite{Zhai2026FeMoco} is not directly comparable to energies of the quantized $H_F$ with its constant term removed. The $1\,\mHa$ bound controls readout error for $H_F$ and excludes changes in energy from fitting and quantization. Fixing $H_F$ lets us compare workspace widths, address layouts, and lookup trees at the same readout accuracy.

Even at fixed query count, minimizing logical $T$ gates can increase magic-state demand and supply time whenever isolated $T$ gates exceed a module's break-even price ($\rho_*=1.90$ for our column encoders, adding 12 CCZ at $\rho=2$ though full recompilation still saves 361 CCZ per query). Certifying separate counts of complete temporary AND blocks and isolated $T$ gates alongside the energy bound would let fault-tolerant compilers target factory architectures directly without repeating the energy proof.

\par\medskip
\begin{acknowledgments}
\textit{Acknowledgments.}---OpenAI Codex and Google Gemini assisted with the search over trial wave functions and circuits and with Lean~4 proof development. The authors directed the work, checked all reported programs with the standalone Lean comparator and analysis scripts described in this paper, and take responsibility for the content of the manuscript.
\end{acknowledgments}

\par\smallskip
\textit{Data and code availability.}---The FeMoco-76 integrals and $\DFTHC$ factors are available in Ref.~\cite{Rubin2025Zenodo}, and Ref.~\cite{DeepMindFormalQC2026} provides the Lean~4 library and P450 specification. The FeMoco-76 Lean~4 specification and verified P450 and FeMoco circuit artifacts will be made available upon publication or reasonable request.

\linespread{0.95}\selectfont
\bibliography{references}
\linespread{1.0}\selectfont

\setcounter{secnumdepth}{1}
\onecolumngrid
\clearpage
\twocolumngrid
\appendix
\section{FeMoco specification and readout proof}
\label{app:proof}
For the fixed-point Hamiltonian $H_F$ with $(R,B,C)=(15,57,19)$ and window $\Delta=0.1\,\Ha$, an eigenstate of energy $E$ maps in the $\SOSSA$ walk~\cite{Low2025SOSSA,King2026SOSSA} to eigenphases $\pm\phi$ with $E = E_{\mathrm{LB}} + \Lambda(1-\cos\phi)$. The $b_{\QPE}=17$-bit phase register ($D_c=2^{17}\ge J+2$, sufficient for the sine-window moment bound) controls forward/backward walk evolution, and the classical decoder maps $y\in\{0,\dots,D_c-1\}$ to
\begin{equation}
  \widehat{E}(y) = E_{\mathrm{LB}} + \Lambda\bigl[1 - |\cos(\pi y/D_c)|\bigr].
  \label{eq:decoder}
\end{equation}
Set $\tau=E_0+\Delta$ and $\varepsilon=1\,\mHa$. For $E\le\tau$, Eq.~\eqref{eq:capped_rmse} targets $E$; since $C_{\tau'}=C_{\tau'}\circ C_\tau$ is 1-Lipschitz for $\tau'\le\tau$, $\tau=E_0+\Delta$ implies all smaller cutoffs. For $E\ge\tau$, $\widehat E\le\tau-a$ ($a>0$) incurs loss $\ge a^2$, so $\Pr[\widehat E\le\tau-a]\le(\varepsilon/a)^2$. Following Ref.~\cite{Shirobokov2026}, this bound applies strictly to the frozen $H_F$, separating quantum circuit optimization from classical tensor preprocessing.

Summing the 11 single-qubit preparation bounds~\cite{DeepMindFormalQC2026} gives catalyst error $\delta=11(7.8\times10^{-10})=8.58\times10^{-9}$. Write the prepared catalyst as $\alpha\ket{c}+\ket{\eta}$ ($\langle c|\eta\rangle=0$, $\|\eta\|\leq\delta$). Let $X$ embed the system with initialized walk ancillas and ideal catalyst $\ket{c}$. For each implementation, the walk $W$ and return operation $V$ satisfy $WX=2XK-VX$ and $WVX=X$ with the same $K=X^\dagger VX$, so the moments $X^\dagger W^n X$ agree by recurrence. For branch states $\ket{\psi_i}=W^{\ell_i}X\ket{\psi}$, this gives a common Gram matrix $G_{ij}=\langle\psi_i|\psi_j\rangle$ and $p_0(y)=|\alpha|^2 c_y^\dagger G c_y$, where $c_y$ combines the window and readout amplitudes. Each branch commutes with the ideal-catalyst projector, so the orthogonal residual contributes without interference and unitarity gives $\sum_y r(y)=\|\eta\|^2\leq\delta^2$. With $L_y=[C_\tau(\widehat E(y))-C_\tau(E)]^2$, Eq.~\eqref{eq:resid} ($p-p_{\rm ref}=r-s$, $s\ge0$) yields
\begin{equation}
  \sum_y [p(y)-p_{\rm ref}(y)]L_y \le \delta^2\max_y L_y .
\end{equation}

\section{Certificates and walk compilation}
\label{app:compilation}
In sum-of-squares form~\cite{Low2025SOSSA,Shirobokov2026}, collecting all positive one-body terms (after shifting negative eigenvalues into hole occupations $2I-\tilde{n}^{(1)}_\ell$) into $H_+\succeq 0$ gives
\begin{align}
  H_F &= E_{\mathrm{LB}}I + H_+ + \frac{1}{2}\sum_{r=0}^{14}\sum_{c=0}^{18} A_{rc}^2, \nonumber\\
  A_{rc} &= W_{rc}I + \sum_{b=0}^{56} w_{rcb}\,\tilde{n}_{r,b},
  \label{eq:h_sossa}
\end{align}
where $\tilde{n}_{r,b}$ are spin-summed rotated orbital occupations ($0\preceq\tilde{n}_{r,b}\preceq 2I$) and $W_{rc}=w_{rc,57}-\sum_{b=0}^{56}w_{rcb}$. This yields the sum-of-squares lower bound $E_{\mathrm{LB}}\approx -213.348005\,\Ha$ (certified as an exact rational in Lean) and normalization $\Lambda = 179.5533\,\Ha$.

Given a normalized 113-electron witness state $\ket{\Psi}$ with certified upper bound $E_0\le\bra{\Psi}H_F\ket{\Psi}\le E_{\mathrm{ub}}$, the certified window width $g$ (measured from $E_{\mathrm{LB}}$, distinct from an excitation gap) and effective normalization $\lambda_{\mathrm{eff}}$ are
\begin{equation}
  g = E_{\mathrm{ub}} + \Delta - E_{\mathrm{LB}},
  \qquad
  \lambda_{\mathrm{eff}} = \sqrt{g(2\Lambda - g)},
  \label{eq:lambda_eff}
\end{equation}
for the padded 17-bit sine window. Applying Eq.~\eqref{eq:query_cond} with these parameters gives a local sensitivity of about 6.7 queries per $\mHa$ near the final schedule.

The 200-determinant CIPSI witness gives $E_{\mathrm{ub}}=-208.290\,\Ha$ ($J=68{,}095$ at $\varepsilon_{\mathrm{id}}=0.985630\,\mHa$). For the 6,000-determinant OO-SCI witness in rational orbitals, Lean~4 certifies $E_{\mathrm{ub}}\approx -208.695044\,\Ha$ (exact rational bound; $J=65{,}404$ initially). At $\varepsilon_{\mathrm{id}}=0.999875\,\mHa$, $J=64{,}472$ (OO-SCI) and $67{,}125$ (CIPSI; Fig.~\ref{fig:variational}).

\textit{Rotations.}---An inner reflection separates two Givens sequences~\cite{Kivlichan2018,Shirobokov2026} that stream angles into an 11-bit catalyst~\cite{Shirobokov2026} via $4\,T$ temporary ANDs erased by $X$ measurement and Clifford feedback~\cite{Gidney2018Halving}. In each of the 148 tail rotations ($b=14$), two top bits act by Clifford phases, one bit and the final carry use isolated $T$ gates, and 11 low bits add into the catalyst: $1+13+11=25$ ANDs ($100\,T$) plus $2$ isolated $T$ ($8b-10=102\,T$). Extending the $98\,T$ restricted 13-bit apex of Ref.~\cite{Shirobokov2026} to full range adds one AND ($+4\,T$) for the same $102\,T$ ($100\,T$ in ANDs). Both $b=14$ tail and 13-bit apex encodings represent the same $4\pi/2^{15}$ grid using the sign and $2\theta$ symmetries of Ref.~\cite{Shirobokov2026}; both cores total $78.4\%$ of $\mathcal C$'s interior cost.

\begin{table*}[t]
\centering
\caption{Minimum-volume four-AutoCCZ-factory configurations for FeMoco-76 ($p_{\mathrm{phys}}=10^{-3}$, $1\,\mu\mathrm{s}$ cycle, $50\%$ routing overhead, $p_{\mathrm{fail}}<10\%$). The Tail-only column credits only the 296 tail rotations per query ($29{,}600\,T$) at four $T$ gates per CCZ and charges all other gates as isolated, retaining $(27,15,25)$ and $r_f=125$ ($p_{\mathrm{fail}}=7.55\text{--}8.56\%$).}
\label{tab:app_physical}
\footnotesize
\setlength{\tabcolsep}{3.5pt}
\begin{tabular*}{\textwidth}{@{\extracolsep{\fill}}llcrrcrrrr@{}}
\toprule
Design & Demand & $(d,d_1,d_2)$ & $r_f$ & $p_{\mathrm{fail}}$ & ms/step & Supply (h) & Phys.\ (M) & Vol.\ ($\mathrm{M\cdot h}$) & Tail-only (h) \\
\midrule
Low \textit{et al.}~\cite{Low2025SOSSA} ($Q=1{,}454$) & $K_{\mathrm{Toff}}$ & 27,17,25 & 125 & 7.94\% & 457.2 & 8.708 & 4.372 & 38.07 & --- \\
Fu \& Shang~\cite{Fu2026Givens} ($Q=1{,}454$) & $K_{\mathrm{Toff}}$ & 27,17,25 & 125 & 7.13\% & 410.3 & 7.815 & 4.372 & 34.16 & --- \\
$\mathcal{A}$ \quad Shared (CIPSI) & $K_{\mathrm{mix}}$ & 27,15,25 & 125 & 7.97\% & 371.7 & 7.030 & 2.368 & 16.65 & 7.547 \\
$\mathcal{B}$ \quad Shared (OO-SCI) & $K_{\mathrm{mix}}$ & 27,15,25 & 125 & 7.55\% & 371.6 & 6.656 & 2.368 & 15.76 & 7.146 \\
\textbf{$\mathcal{C}$ \quad Packed (OO-SCI)} & $\mathbf{K_{\mathrm{mix}}}$ & \textbf{27,15,25} & \textbf{125} & \textbf{7.27\%} & \textbf{360.4} & \textbf{6.454} & \textbf{2.332} & \textbf{15.05} & \textbf{6.704} \\
$\mathcal{C}$ \quad Optimistic ($4\,T/\mathrm{CCZ}$) & $K_{T/4}$ & 29,15,23 & 115 & 9.78\% & 278.6 & 4.989 & 2.535 & 12.65 & --- \\
\bottomrule
\end{tabular*}
\end{table*}

\begin{table}[t]
\centering
\caption{FeMoco-76 variational witness scan under the revised ideal allowance ($\varepsilon_{\mathrm{id}}=0.999875\,\mHa$). Only the 6,000-determinant $(58\alpha,55\beta)$ witness ($E_{\mathrm{ub}}\approx -208.695044\,\Ha$) enters replayed circuits $\mathcal{B}$ and $\mathcal{C}$.}
\label{tab:app_witness}
\footnotesize
\begin{tabular*}{\columnwidth}{@{\extracolsep{\fill}}lrrr@{}}
\toprule
Method & $D$ & Spin pop. & Computed $J$ \\
\midrule
CIPSI (ref.) & 200 & $(57\alpha,56\beta)$ & 67,125 \\
OO-SCI & 3,000 & $(57\alpha,56\beta)$ & 65,349 \\
OO-SCI & 4,000 & $(58\alpha,55\beta)$ & 64,527 \\
OO-SCI & 5,000 & $(58\alpha,55\beta)$ & 64,476 \\
\textbf{OO-SCI ($\mathcal{B},\mathcal{C}$)} & \textbf{6,000} & $\mathbf{(58\alpha,55\beta)}$ & \textbf{64,472} \\
OO-SCI & 8,000 & $(58\alpha,55\beta)$ & 64,404 \\
OO-SCI & 10,000 & $(58\alpha,55\beta)$ & 64,379 \\
OO-SCI & 12,000 & $(58\alpha,55\beta)$ & 64,362 \\
\bottomrule
\end{tabular*}
\end{table}

\begin{table}[t]
\centering
\caption{Logical width partition ($Q$) and interior $T$-gate breakdown per walk query for FeMoco-76 circuits $\mathcal{B}$ and $\mathcal{C}$. The $432\,T$ column-encoder saving splits equally ($216\,T$ each) across inner lookup and phase unloading.}
\label{tab:app_step}
\scriptsize
\setlength{\tabcolsep}{2.5pt}
\begin{tabular*}{\columnwidth}{@{\extracolsep{\fill}}lrrr@{}}
\toprule
Component & $\mathcal{B}$ & $\mathcal{C}$ & $\mathcal{C}-\mathcal{B}$ \\
\midrule
Active boundary (sys., clock, cat., walk) & 220 & 218 & $-2$ \\
Step-live alias payloads (outer + inner) & 36 & 32 & $-4$ \\
Peak $\SELECT$ scratch workspace & 493 & 484 & $-9$ \\
\textbf{Total logical width $Q$} & \textbf{749} & \textbf{734} & $\mathbf{-15}$ \\
\midrule
Givens rotations (two cores, 149 rot.\ each) & 30,396 & 30,396 & 0 \\
Inner lookup and column decoding & 2,376 & 2,160 & $-216$ \\
Row encoding & 2,226 & 1,788 & $-438$ \\
Selection trees & 1,860 & 1,788 & $-72$ \\
Outer state preparation & 1,220 & 816 & $-404$ \\
Spin exchange and exit & 608 & 608 & 0 \\
Midpoint arithmetic & 620 & 604 & $-16$ \\
Phase unloading & 456 & 240 & $-216$ \\
Reflections & 220 & 204 & $-16$ \\
Routing and masks & 352 & 152 & $-200$ \\
\textbf{Total interior $T$ gates per query} & \textbf{40,334} & \textbf{38,756} & $\mathbf{-1{,}578}$ \\
\bottomrule
\end{tabular*}
\end{table}

\textit{Slot routing.}---Writing $k$ in Eq.~\eqref{eq:address_map} in 6-bit binary as $k_5 k_4 k_3 k_2 k_1 k_0$: for $0\le k<24$, the four block bits are \texttt{1111} and the 6-bit slot is $\texttt{0}k_4 k_3 k_2 k_1 k_0$; for $24\le k\le 37$ (\texttt{011xxx} or \texttt{100xxx}), the four block bits of $k-24$ equal $k_5 k_2 k_1 k_0$ and the 6-bit slot is fixed to $57=(\texttt{111001})_2$. The layout saturates the pair capacity,
\begin{equation}
  N_{\mathrm{pair}} = 15\cdot 29 + 12 = 447 = \left\lceil\frac{855 + 38}{2}\right\rceil.
  \label{eq:capacity}
\end{equation}
Reducing 466 to 447 pairs frees 19 one-hot wires during $\SELECT$; accounting for $+10$ routing and mask wires gives a net scratch saving of 9 qubits ($493\to 484$), plus 2 boundary wires and 4 alias slots for $749\to 734$ (Table~\ref{tab:app_step}).

\textit{Lookup encoders.}---Lookup redesign yields $79.7\%$ of the per-step $T$ reduction: collapsing 76 one-body rows into three aligned leaves ($64+8+4$) with 285 two-body and 5 overflow leaves gives a 293-leaf row encoder ($3+285+5$; $742\to 596\,T$, saving $3\times 146=438\,T$); 60-leaf column trees save $4\times(228-120)=432\,T$ (replacing 57 ANDs at $228\,T$ by a 64-leaf unary tree at $124\,T$ with columns 58--59 and 60--63 merged to $120\,T$); pruned 13- and 32-leaf outer trees save $2\times(280-86)=388\,T$ ($1{,}258\,T$ total). Parity packing saves $280\,T$ ($200\,T$ shared routing/masks, $72\,T$ selection trees, $8\,T$ reflections), and sign cleanup removes $40\,T$.

\section{Witness scan and gate counts}
\label{app:tables}

From $\mathcal B$ to $\mathcal C$ (Table~\ref{tab:app_step}) the $T$ count falls by $3.91\%$ and $Q\cdot T$ by $5.84\%$ ($1.948\to1.834\times10^{12}$). Figure~\ref{fig:variational}(b) uses the $(58\alpha,55\beta)$ subset of Table~\ref{tab:app_witness}. Across the full 16-chunk schedule of $\mathcal{C}$ ($M=64{,}472$ queries), $64{,}456$ interior queries ($38{,}756\,T$), $16$ chunk-boundary queries ($38{,}916\,T$), $17$ chunk joins/endpoints ($148\,T$), and $2$ modular folds ($56\,T$) give $T_{\mathrm{walk}}=2{,}498{,}682{,}020\,T$. Adding sine-window preparation ($72{,}934\,T$), $\IQFT$ ($17{,}066\,T$), and 11-bit catalyst preparation ($1{,}036\,T$) yields the exact canonical count $T=2{,}498{,}773{,}056$ ($Q\cdot T=1{,}834{,}099{,}423{,}104$).

\section{Resource estimates and proof replays}
\label{app:surface}

\textit{Surface-code model and AND breakdown.}---For $n=\lceil 1.5Q\rceil$ logical patches, $f$ AutoCCZ factories (width $q_f$, cycle $r_f$, output failure rate $p_f$), and $p_L(d)=0.1(100p_{\rm phys})^{(d+1)/2}$, the OpenFermion estimator~\cite{McClean2020OpenFermion} computes
\begin{gather}
  Q_{\rm phys} = 2n(d+1)^2+f q_f,\;\; t_{\rm supply}=\lfloor K r_f/f\rfloor\,\mu{\rm s}, \label{eq:supply}\\
  p_{\rm fail} = \min\{1,\,Kp_f+n\,\lfloor K r_f/f\rfloor\,p_L(d)\}. \label{eq:fail}
\end{gather}
In the blockwise decomposition of the interior walk, unary trees, Hadamard-gadget QROM cores, Grover preparation rotations ($2\cdot3\cdot20+4\cdot3\cdot21=372\,T$), and two isolated $T$ per Givens rotation ($298\cdot2=596\,T$) take the isolated rate: $t_{\rm res}^{\mathcal B}=596+372+3\cdot742+2\cdot930+2\cdot960+260=7{,}234$ and $t_{\rm res}^{\mathcal C}=596+372+3\cdot596+2\cdot894+4\cdot120+2\cdot86+2\cdot960+252=7{,}368$ (column and outer encoders are AND networks in $\mathcal B$, unary trees in $\mathcal C$). Subtracting from $t$ gives $t_{\rm AND}^{\mathcal B}=33{,}100$ and $t_{\rm AND}^{\mathcal C}=31{,}388$ ($29{,}600\,T$ tail, $200\,T$ apex, $1{,}588\,T$ non-Givens). Tail-only four-$T$ credit gives $6.704\,\mathrm{h}$ ($23.0\%$ below Low \textit{et al.}; Table~\ref{tab:app_physical}), optimistic four-$T$ gives $4.989\,\mathrm{h}$ on $2.535\text{M}$ qubits, and only $K_{\rm mix}$ enters Fig.~\ref{fig:climax}.

\textit{Component savings and comparison inputs.}---The 361 CCZ/query saving in Fig.~\ref{fig:recompilation}(c) is $219$ (row) $+54$ (outer) $+88$ (packing) $+12$ (cleanup) $-12$ (columns). In Fig.~\ref{fig:climax}(a), Ref.~\cite{Low2025SOSSA} Table~I gives $(Q,\TOFF)=(3628,1.2\times10^{11})$ (SF~\cite{Berry2019Qubitization}), $(6404,5.3\times10^{10})$ (DF~\cite{vonBurg2021}), $(2196,3.2\times10^{10})$ (THC~\cite{Lee2021THC}), and $(1512,4.3\times10^9)$ (Sym.\ THC~\cite{Caesura2025,Low2025SOSSA}). For $\sigma_{\rm PEA}=1\,\mHa$, $\lambda_{\rm eff}=43.6538\,\Ha$ (Ref.~\cite{Low2025SOSSA}, Table~V) gives $\lceil\pi\lambda_{\rm eff}/(2\sigma_{\rm PEA})\rceil=68{,}572$ queries. Ref.~\cite{Fu2026Givens}, Table~IV, gives $(9,15)$ bits and $14{,}629\to13{,}129$ Toffolis per query. For $\mathcal C$, $743{,}474{,}744/64{,}472\simeq11{,}531.75$ CCZ per query.

\textit{Comparator replays.}---Replaying each Lean~4 export with the standalone comparator~\cite{LeanComparator2025} confirmed exact specification and cost-bound match using only \texttt{propext}, \texttt{Classical.choice}, and \texttt{Quot.sound}, with zero \texttt{sorry} or native Toffolis: single-core replay took $6.48\,\mathrm{h}$ ($99.9\,\mathrm{GiB}$, $\mathcal{A}$), $11.56\,\mathrm{h}$ ($83.4\,\mathrm{GiB}$, $\mathcal{B}$), $12.68\,\mathrm{h}$ ($82.4\,\mathrm{GiB}$, $\mathcal{C}$), and $7.00\,\mathrm{h}$ ($105.0\,\mathrm{GiB}$, P450).

\end{document}